\documentclass[11pt]{article}
\usepackage[margin=0.9in]{geometry}
\usepackage[T1]{fontenc}
\usepackage{booktabs,microtype,tikz}
\usepackage[hidelinks]{hyperref}
\usepackage{caption}
\title{Wav2Nano: A 157 KB Distilled Speech Model for On-Device Vocal Affect Estimation}
\author{Sabber Ahamed\thanks{\href{https://sabberahamed.com}{sabberahamed.com}\enspace$\cdot$\enspace\href{mailto:sabbers@gmail.com}{sabbers@gmail.com}}\\[3pt]\small Independent Researcher}
\date{}
\begin{document}
\maketitle
\begin{abstract}
I distilled Wav2Nano, a 157~KB speech model with roughly 10,000 times fewer parameters than its WavLM teacher, to estimate vocal affect on iPhone and Android. The model scores how energized, assertive, and positive or negative a voice sounds. For ten seconds of speech, Wav2Nano requires 0.840 billion floating-point operations (GFLOPs), compared with 360.624 GFLOPs for WavLM and 1.564 GFLOPs for a Wav2Small reimplementation. On one Apple M3 CPU thread, Wav2Nano scored the same window in 19.52~ms at the median, compared with 35.15~ms for Wav2Small. My first student gave nearly identical arousal and dominance scores and struggled to distinguish happy from angry speech. I kept the architecture fixed and revised the training targets and loss weights. On a 14-speaker CREMA-D subset, the student's AUC for ranking happy speech above angry speech rose from 0.40 to 0.707. This improvement came at the same inference cost.
Across five matched ten-second speech recordings, median warm latency was 20.58~ms on an iPhone 15 Plus and 138.23~ms on a Moto G Play (2024).
\end{abstract}

\section{Introduction}
On a phone, the cost of analyzing speech recurs with every new segment of audio. The model must fit in memory and return a prediction while the microphone continues recording. Work on keyword spotting illustrates why architecture matters here. Zhang et al.~\cite{helloedge} compared speech models under microcontroller memory and compute budgets and found that a network built with depthwise-separable convolutions achieved 95.4\% keyword accuracy.

Can a simpler model also learn useful distinctions in how someone speaks? Wav2Small offers a precedent for this task. Kounadis-Bastian et al.~\cite{wav2small} used a large speech model to teach a convolutional student with 72,000 parameters to estimate vocal affect. That result led me to ask which distinctions a smaller student could retain and how much computation it would save on each prediction.

In this experiment, I optimized a model for three aspects of vocal affect: how energized a voice sounds (arousal), how assertive it sounds (dominance), and how positive or negative its delivery sounds (valence). I used the WavLM Transformer~\cite{wavlm} to generate training targets and built Wav2Nano around local convolutional filters and learned pooling. I then compared the models' operation counts, timed the two compact models on the same CPU, and examined what the student learned on each of the three dimensions.

\newpage
\section{Distillation process}
\begin{figure}[ht]\centering
\begin{tikzpicture}[x=1cm,y=1cm,font=\scriptsize\sffamily,>=stealth,
 wire/.style={->,draw=black!58,line width=.55pt}]
\definecolor{teacherink}{HTML}{315686}
\definecolor{studentink}{HTML}{A44B25}
% A single waveform branches into the two encoders.
\draw[black!30] (-.9,0)--(.9,0);
\draw[black!85,line width=.7pt] plot[domain=-.9:.9,samples=160]
 (\x,{.33*(.26+exp(-10*(\x+.25)^2)+.6*exp(-24*(\x-.49)^2))*sin(1700*\x)});
\node[align=center] at (0,-.84) {16 kHz\\speech};
\draw[black!55] (.9,0)--(1.1,0);
\foreach \y in {1,-1}{\draw[wire] (1.1,0)--(1.1,\y)--(1.72,\y);}
\node[anchor=west,font=\small\sffamily\bfseries,text=teacherink] at (1.78,1.68) {WavLM teacher};
\node[anchor=west,font=\small\sffamily\bfseries,text=studentink] at (1.78,-.30) {Wav2Nano student};
% Learned audio features versus a time-frequency image.
\foreach \i in {0,...,9}{
 \pgfmathsetmacro{\h}{.09+.19*abs(sin(47*\i))}
 \draw[teacherink,line width=2pt] (1.9+.14*\i,1-\h)--(1.9+.14*\i,1+\h);}
\foreach \i in {0,...,12}{\foreach \j in {0,...,5}{
 \pgfmathtruncatemacro{\shade}{13+68*abs(sin(19*\i+32*\j))*abs(cos(12*\i-26*\j))}
 \fill[studentink!\shade] (1.86+.11*\i,-1.29+.095*\j) rectangle ++(.105,.089);}}
\node at (2.55,.48) {Learned features};
\node at (2.55,-1.52) {Log-mel frames};
\foreach \y in {1,-1}{\draw[wire] (3.45,\y)--(3.94,\y);}
% Long-range attention arcs across a small illustrative sequence.
\foreach \i/\j/\h in {0/7/.83,1/5/.62,2/6/.55,0/3/.36,4/7/.36}{
 \draw[teacherink!80,line width=.65pt] (4.1+.30*\i,.90)
 .. controls +(0,\h) and +(0,\h) .. (4.1+.30*\j,.90);}
\foreach \i in {0,...,7}{\fill[teacherink] (4.1+.30*\i,.87) circle (2.25pt);}
\node at (5.15,.48) {24 Transformer layers};
% Stacked feature planes with a local receptive field and pointwise mixing.
\foreach \d in {.22,.11,0}{
 \filldraw[fill=studentink!10,draw=studentink!75] (4.06+\d,-1.26+\d) rectangle ++(.84,.47);}
\draw[step=.14,studentink!30,very thin] (4.06,-1.26) grid (4.90,-.79);
\filldraw[fill=studentink!55,draw=studentink] (4.30,-1.18) rectangle ++(.23,.23);
\draw[studentink!65] (4.53,-.95)--(5.50,-.84) (4.53,-1.18)--(5.50,-1.17);
\foreach \i in {0,1,2}{\filldraw[fill=studentink!25,draw=studentink] (5.50+.14*\i,-1.17) rectangle ++(.11,.33);
 \draw[studentink] (5.60+.14*\i,-1.0)--(6.18,-1.0);}
\fill[studentink] (6.18,-1) circle (2pt);
\node at (5.15,-1.52) {Depthwise + pointwise};
\foreach \y in {1,-1}{\draw[wire] (6.44,\y)--(6.99,\y);}
% Pooling gathers frame-level values before the output head.
\foreach \y/\ink in {1/teacherink,-1/studentink}{
 \foreach \i/\w in {0/.5,1/1.1,2/.7,3/1.4,4/.5}{
 \fill[\ink] (7.15,\y-.26+.13*\i) circle (1.2pt);
 \draw[\ink!75,line width=\w pt] (7.15,\y-.26+.13*\i)--(8.12,\y);}
 \fill[\ink] (8.12,\y) circle (2.4pt);
 \draw[wire] (8.26,\y)--(8.85,\y);
 \foreach \i in {0,1,2}{
 \draw[\ink!70] (8.85,\y)--(9.25,\y-.22+.22*\i);
 \fill[\ink] (9.25,\y-.22+.22*\i) circle (2pt);}}
\node at (7.65,.48) {Mean \& spread};
\node at (7.65,-1.52) {64 pooled values};
\foreach \y in {1,-1}{
 \node[anchor=west,align=left] at (9.45,\y) {Arousal\\Dominance\\Valence};}
\end{tikzpicture}
\caption{Two paths from speech to vocal affect. The teacher's attention links distant frames. The student applies local filters, mixes channels and learns how much each frame contributes. During first-stage training, the teacher supplies the three targets. Only the student runs on the phone.}\label{fig:arch}
\end{figure}
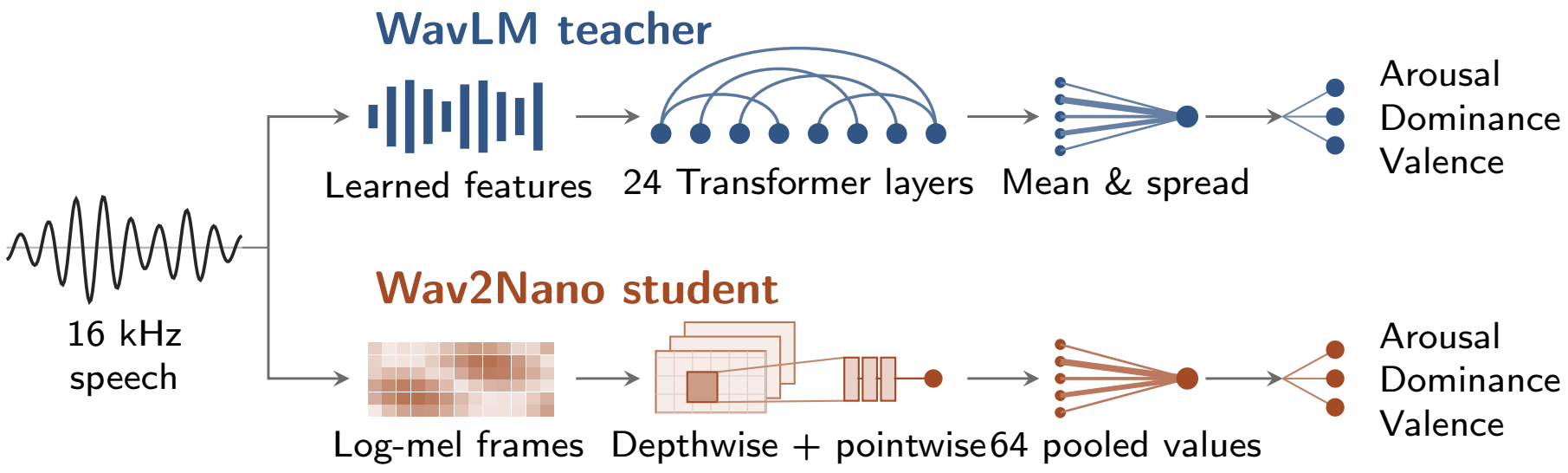

I replaced the teacher's Transformer-based encoder with a compact convolutional encoder and trained the student to reproduce the teacher's affect predictions. The Odyssey WavLM teacher uses 24 Transformer layers to relate speech frames across a clip~\cite{wavlm}. In Wav2Nano, I used convolutions to detect local patterns in time and frequency. I kept two standard convolutions up front and used four depthwise-separable blocks farther into the network. Each block filters the channels separately and then mixes them with a $1\times1$ convolution. I reduced the frame rate between blocks and let the student learn which frames to emphasize when scoring the whole clip (Figure~\ref{fig:arch}).

To train the student, I mixed two audio excerpts and gave both models the same waveform. I used the teacher's three scores as targets for the student. The recipe draws on CREMA-D and LibriSpeech for speech, FSD50K for everyday sounds, and FMA for music. The local starter set contains 10,145 speech clips (10.64 hours).

For every clip, the student returns three continuous scores: arousal, dominance and valence. In the first version, dominance rose and fell almost exactly with arousal (Pearson $r=0.995$ on the CREMA-D evaluation subset). Valence also tended to rank angry recordings above happy ones. I wanted to improve those two scores within the same three-output model.

I resumed training at step 130,000 with the same architecture. To generate training targets, I used emotion2vec+ large~\cite{e2v}, which estimates probabilities for nine emotion categories. I assigned each category a value on each of the three dimensions and averaged those values using the probabilities as weights. For example, I assigned anger a dominance value of 0.75 and fear a value of 0.20, so the training target could distinguish two emotions that both sound energetic. I also sampled emotional speech more often and gave the dominance and valence errors more weight during training. The shipped checkpoint, at step 230,000, still returns one arousal score, one dominance score and one valence score per clip.

\paragraph{What training cost.} I used an NVIDIA RTX 4090 for training. The RTX 4090 has a peak FP32 rate of 82.6 TFLOP/s~\cite{ada}. The timestamps from step 10,000 to step 130,000 span 15 hours 32 minutes. For a five-second example, the counted student forward and backward passes require 1.401 GFLOPs and the teacher prediction requires 180.006 GFLOPs. At the recipe batch size of 128, an update with the teacher running costs about 23.22 TFLOPs of model work. Using saved targets reduces that example to 0.179 TFLOPs for the student update, with a separate one-time cost to generate the targets.

\newpage
\section{Results}
\subsection{Compute cost}
I first compared the arithmetic each model requires to score the same ten-second waveform. I counted one multiplication and one addition per multiply--accumulate. Table~\ref{tab:comparison} gives those counts alongside the timings available under a common protocol. The counts cover convolutions and matrix products. Elapsed time also includes normalization, nonlinear functions and memory access.

\begin{table}[ht]\centering\small
\caption{Parameters, forward compute and warm CPU latency for one ten-second, 16 kHz input. One GFLOP is $10^9$ floating-point operations. Each multiply--accumulate counts as two operations. Latencies are milliseconds on one M3 CPU thread.}\label{tab:comparison}
\begin{tabular}{lrrrr}\toprule
Model & Parameters & GFLOPs & Median (ms) & p95 (ms)\\\midrule
WavLM (teacher) & 318,607,043 & 360.624 & --- & ---\\
Wav2Small (local baseline) & 67,577 & 1.564 & 35.15 & 38.86\\
Wav2Nano (distilled) & 31,459 & 0.840 & 19.52 & 21.51\\\bottomrule
\end{tabular}
\end{table}

Wav2Nano uses about $1/429$ of its teacher's counted work and 46.3\% fewer operations than Wav2Small. Of the student's 0.840 GFLOPs, 0.051 go to converting the waveform into frequency features, 0.723 to the convolutional encoder and 0.067 to the pooling projections and output head (rounded independently). One early convolution accounts for 71.3\% of the total. It processes 4,999 frames across 26 frequency bands with 16 input and 16 output channels and a $3\times3$ kernel. Counting two operations per multiply--accumulate gives $2(4999)(26)(16)(16)(9)=598.9$ million FLOPs for that layer alone.

\subsection{Inference latency}
I next asked whether fewer operations shortened the wait for a score. I ran the compact models on a 15-inch M3 MacBook Air with macOS 27.0 and ONNX Runtime 1.27.0. I used one CPU thread, disabled the CPU memory arena, and supplied the same synthetic waveform to both models. After 20 warmup calls, I timed 200 calls per model and window length. I started the timer with the waveform ready, so the measurement includes the model's acoustic preprocessing.

For ten seconds of speech, Wav2Nano reduced median latency from 35.15 to 19.52~ms, a 44.5\% reduction. For five seconds, its median and 95th percentile were 8.53 and 9.68~ms, compared with 18.21 and 19.89~ms for Wav2Small. On iPhone and Android the software checks the speaker every 2.5 seconds and runs affect analysis every ten seconds on the speech it accepts. Those intervals describe when the phone has audio ready to score. The table reports how long scoring takes on the Mac.

\subsection{Model size}
I packaged the 31,459-parameter student in a single full-precision (FP32) ONNX file of about 157~KB, including the acoustic preprocessing. I also tried an 8-bit export. It weakened arousal and valence discrimination, so I shipped FP32. In a qualitative microphone check on a Moto G Play, the compact model retained the expected valence ordering while a larger recurrent variant reversed it. That observation also favored the compact model for deployment.

\newpage
\subsection{Inference on physical handsets}
I ran the FP32 models in release builds on an iPhone 15 Plus (iOS 27.2) and a Moto G Play (2024, Android 14). Both used ONNX Runtime with one intra-op CPU thread. The timer started with a 16~kHz waveform ready and covered tensor creation, the app's native runtime call, output retrieval and tensor disposal. Audio capture, speaker gating and file decoding occurred before timing.

\begin{table}[ht]\centering\small
\caption{Warm Wav2Nano latency (ms) by input duration. For each length, each phone scored the same fixed synthetic waveform 200 times after 20 warmup calls.}\label{tab:phone-duration}
\begin{tabular}{lrrrr}\toprule
& \multicolumn{2}{c}{iPhone 15 Plus} & \multicolumn{2}{c}{Moto G Play (2024)}\\
\cmidrule(lr){2-3}\cmidrule(lr){4-5}
Input & Median & p95 & Median & p95\\\midrule
2.5 seconds & 5.35 & 5.93 & 32.90 & 36.32\\
5 seconds & 10.81 & 11.69 & 65.07 & 72.70\\
10 seconds & 20.87 & 22.57 & 131.19 & 154.60\\\bottomrule
\end{tabular}
\end{table}

Median latency grew approximately fourfold on both phones as input duration increased from 2.5 to ten seconds (Table~\ref{tab:phone-duration}). Initialization mattered on the Moto. Its first ten-second call, including session setup, took 819~ms.

\begin{table}[ht]\centering\small
\caption{Median warm latency (ms) across the same five ten-second LibriSpeech recordings on each handset. All five calls succeeded for each model on each phone. Wav2Small used locally initialized weights as a timing baseline.}\label{tab:phone-speech}
\begin{tabular}{lrr}\toprule
Model & iPhone 15 Plus & Moto G Play (2024)\\\midrule
Wav2Nano & 20.58 & 138.23\\
Wav2Small & 40.04 & 220.84\\
Odyssey WavLM & 5,274.56 & 40,209.97\\\bottomrule
\end{tabular}
\end{table}

On the Moto, the teacher took four times the recording duration to score ten seconds of speech. The ratio of teacher to student median latency was about $291\times$ (Table~\ref{tab:phone-speech}). Each handset contributed one matched run, so these data characterize the tested devices and sessions.

I also replayed all 7,442 CREMA-D utterances from 91 speakers at their original lengths on the Moto. Both compact models completed every clip. Wav2Nano took 33.19~ms at the median and 48.40~ms at p95, compared with 55.19 and 78.57~ms for Wav2Small. For Wav2Nano, median latency rose from 24.92~ms for utterances under two seconds ($n=877$) to 60.18~ms for utterances of four to 5.01 seconds ($n=84$). This replay measured runtime across utterance lengths. Affective discrimination by duration remains untested.

During a live iPhone check-in, five 9.99-second windows arrived about ten seconds apart. Once audio reached the model service, median latency was 49.46~ms (range 46.07--66.06~ms). The small sample supports a description of this session only.

\newpage
\subsection{Predictive performance}
To see what survived distillation, I first examined the archived comparison at step 50,000. On the original CREMA-D test using broad emotion groups, the teacher and student scored 0.831 and 0.812 AUC for arousal, a gap of 0.019. For valence they scored 0.719 and 0.521, a gap of 0.198. A single accuracy figure would hide how differently the two dimensions responded to compression.

For the production model I used three contrasts on acted speech. For arousal I compared angry, fearful and happy recordings with sad, neutral and disgusted recordings. For dominance I compared anger with fear. For valence I compared happiness with anger. AUC measures how often the model ranks a randomly chosen example from the first group above one from the second, counting ties as half. An AUC of 0.5 corresponds to chance ranking.

\begin{center}
\begin{tabular}{lrrr}
\toprule
Production model & CREMA-D & RAVDESS & EmoDB (German)\\
\midrule
Arousal AUC & 0.826 & 0.722 & 0.847\\
Dominance AUC & 0.927 & 0.797 & 0.804\\
Valence AUC & 0.707 & 0.792 & 0.678\\
Arousal--dominance correlation & 0.646 & 0.223 & 0.481\\
\bottomrule
\end{tabular}
\end{center}

On the same 1,148 CREMA-D recordings from 14 speakers~\cite{cremad}, re-distillation raised happy-versus-angry AUC from 0.40 to 0.707 and lowered arousal--dominance correlation from 0.995 to 0.646. RAVDESS and the German EmoDB corpus provide two further tests across datasets~\cite{ravdess,emodb}. The earlier teacher comparison used a different clip selection and valence contrast, so it cannot establish teacher parity for the shipped model. The first-stage file inventory also leaves open whether these 14 voices appeared earlier in training. The experiments measure discrimination on acted speech. Agreement with listeners on spontaneous speech remains an open question.

\section{Conclusion}
I set out to estimate vocal affect on a phone while a person speaks. Wav2Nano scores ten seconds of audio in 0.840 GFLOPs, about $1/429$ of WavLM's counted work, and takes 19.52~ms at the median on one M3 CPU thread. Changing how I trained the student improved valence discrimination without increasing its inference cost. To reduce that cost further, I would start with the early convolution that consumes 71.3\% of its arithmetic. On the fixed ten-second input, Wav2Nano took 20.87~ms on the iPhone 15 Plus and 131.19~ms on the Moto G Play (2024) at the median (Table~\ref{tab:phone-duration}).

\enlargethispage{3\baselineskip}\begingroup\setlength{\parskip}{0pt}\endgroup
\end{document}